\documentclass[11pt,a4paper]{article}
\usepackage[margin=22mm]{geometry}
\usepackage{newtxtext,newtxmath}
\usepackage{amsmath,graphicx,siunitx,booktabs,tabularx,array,placeins,float,microtype}
\usepackage[hidelinks]{hyperref}
\hypersetup{pdftitle={Ignition-temperature characteristics of micron-sized silicon particles},pdfauthor={Liulin Cen, Yong Qian, Xingcai Lu, XiaoCheng Mi}}
\newcolumntype{Y}{>{\raggedright\arraybackslash}X}
\begin{document}
\begin{center}
{\LARGE\bfseries Ignition-temperature characteristics of\\[3pt] micron-sized silicon particles\par}
\vspace{12pt}
{\large Liulin Cen$^{1,2}$, Yong Qian$^{2}$, Xingcai Lu$^{2}$, and XiaoCheng Mi$^{1,3,*}$\par}
\vspace{7pt}
\small
$^1$Department of Mechanical Engineering, Eindhoven University of Technology, Eindhoven, The Netherlands\\
$^2$Key Laboratory for Power Machinery and Engineering of the Ministry of Education, Shanghai Jiao Tong University, Shanghai 200240, PR China\\
$^3$Eindhoven Institute for Renewable Energy Systems, Eindhoven University of Technology, Eindhoven, The Netherlands\\
$^*$Corresponding author: \href{mailto:x.c.mi@tue.nl}{x.c.mi@tue.nl}
\end{center}

\begin{abstract}
The ignition characteristics of individual spherical silicon particles with diameters of \SIrange[range-phrase=--,range-units=single]{20}{50}{\micro\metre} were investigated in methane-combustion products containing 21\% residual oxygen using synchronized particle-resolved high-speed imaging and thermal-runaway calculations. Over nominal gas temperatures of 1676--1910~K, the ignition frequency increased with increasing gas temperature and decreasing particle size. No ignition was observed at the lowest condition. A physics-based model of solid-state oxide growth predicted no
thermal runaway before melting over the examined particle sizes. Within the examined size range and heating histories, the observed ignition events followed melting, although melting did not always lead to ignition.
\end{abstract}

\section{Introduction}
Silicon is a promising recyclable energy carrier because of its abundance and high energy density \cite{Bergthorson2015}, and stable dust flames and single-particle combustion have been demonstrated \cite{Heng2025,Heng2026,Weiser2026Chapter}. Yet ignition governs combustion efficiency, and no particle-resolved ignition-temperature measurements are available for isolated micron-sized silicon particles. Ignition frequencies were measured for silicon particles in methane-combustion products containing 21\% residual oxygen. The calculations test whether solid-state oxidation can trigger thermal runaway before melting.

\section{Experiments}
\begin{figure}[!htbp]
  \centering
  \includegraphics[trim=20bp 68bp 20bp 40bp,clip,width=0.97\textwidth]{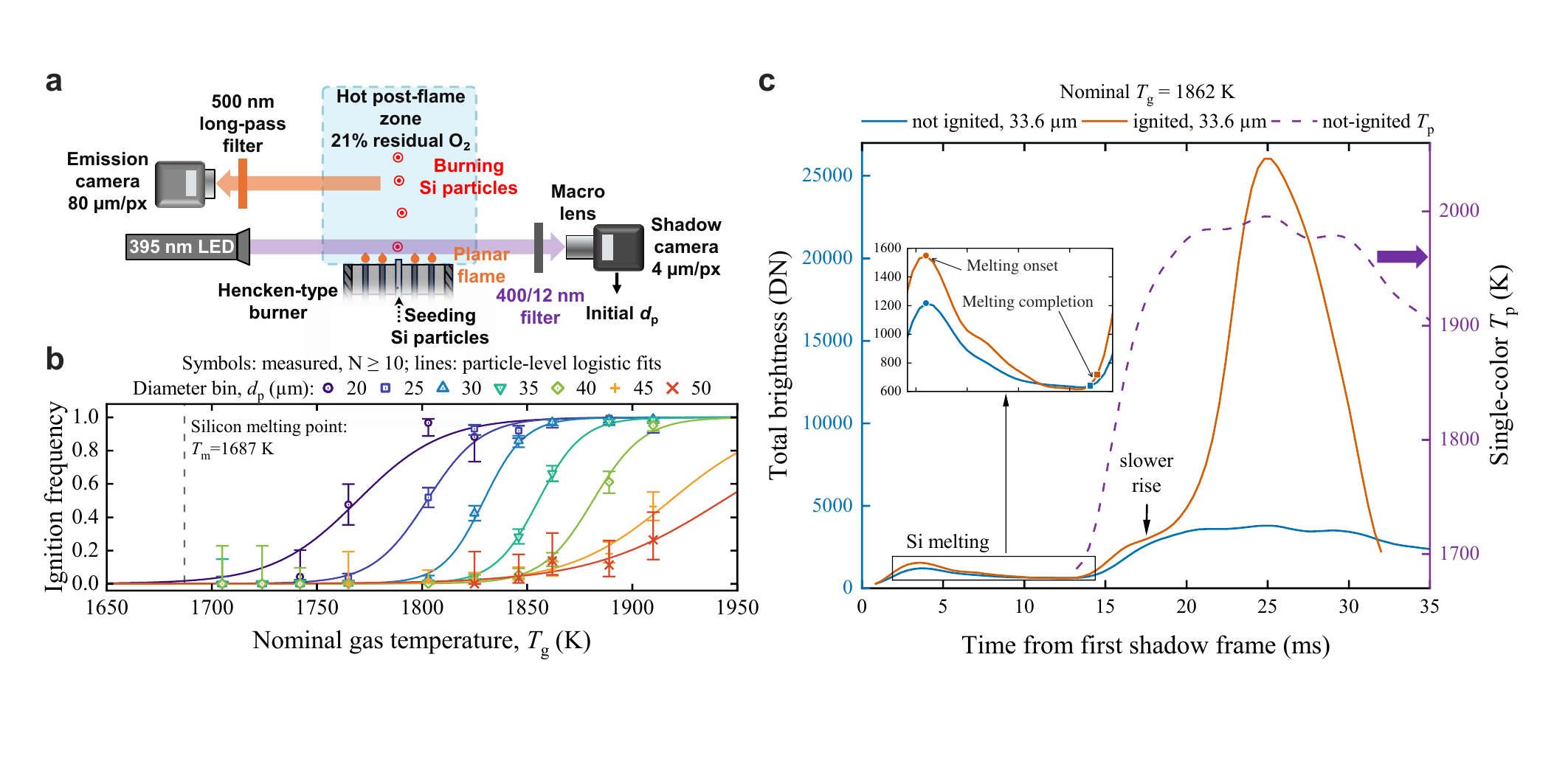}
  \caption{Experiments at 21\% residual oxygen. (a) Apparatus and measured quantities. (b) Diameter-bin-averaged ignition frequencies ($N\geq10$ particles per bin), 95\% Wilson intervals, and particle-level logistic fits. (c) Total-luminosity histories in camera digital numbers (DN) of matched ignited and non-ignited \SI{33.6}{\micro\metre} particles at nominal $T_{\mathrm{g}}=1862$~K, together with the single-color temperature of the non-ignited particle. The inset marks melting onset and completion.}
  \label{fig:experiment}
\end{figure}

The apparatus follows Ref.~\cite{Cen2026} (Figure~\ref{fig:experiment}a). Silicon particles were electrostatically fed through a central capillary into the hot products above a Hencken burner. Shadowgraphy (395~nm backlight, 400/12~nm filter, \SI{4}{\micro\metre}\,px$^{-1}$) measured initial projected diameters. The optical resolution was \SI{4.4}{\micro\metre} (USAF 1951 target), and the median within-track diameter standard deviation was \SI{0.3}{\micro\metre}. A synchronized monochrome camera (500~nm long-pass filter, \SI{80}{\micro\metre}\,px$^{-1}$) recorded luminosity. Both cameras imaged from just above the central tube at 2500~frames~s$^{-1}$. Tracks were matched, with time zero at the first shadow frame.

Particle diameters were grouped in \SI{5}{\micro\metre}-wide bins centered at \SIrange[range-phrase=--,range-units=single]{20}{50}{\micro\metre}; powder characterization is provided in Ref.~\cite{Heng2026}. The nominal gas temperature ($T_{\mathrm{g}}$), defined as the 6--11~mm mean above the burner, ranged from 1676 to 1910~K across 11 conditions. Representative images, thermocouple corrections, temperature-sensitivity estimates, and numerical heating histories are provided in the Supplementary Material. The post-flame gas contained 21\% oxygen, approximately 17\% water vapor, and 8.5\% carbon dioxide.

Figure~\ref{fig:experiment}b shows the diameter-bin-averaged ignition frequencies. No particle ignited at nominal $T_{\mathrm{g}}=1676$~K. The estimated temperature range includes the silicon melting point ($T_{\mathrm{m}}=1687$~K; Supplementary Table~S2). Ignition became more frequent as $T_{\mathrm{g}}$ increased and was more frequent for smaller particles, consistent with earlier silicon-dust experiments \cite{Weiser2009}. This size dependence may reflect both size-dependent oxidation rates \cite{Mi2022} and the gas-temperature history: larger particles finished melting farther downstream, where the gas was cooler (Supplementary Figure~S3).

Figure~\ref{fig:experiment}c compares the total luminosity over time for one ignited and one non-ignited particle. The luminosity drop marks melting of the silicon core: while latent-heat absorption holds $T_{\mathrm{p}}$ near $T_{\mathrm{m}}$, the spectral emissivity of silicon over the detector-sensitive visible and near-infrared band decreases from approximately 0.4--0.45 in the solid to 0.2--0.3 in the liquid \cite{MillsCourtney2000}. This decrease and core contraction both reduce the signal. For particles classified as non-ignited, single-color pyrometry uses the filtered total luminosity at melting completion (1687~K) \cite{Cen2026} and assumes negligible changes in diameter and effective emissivity thereafter. The event-identification procedure is given in the Supplementary Material. Ignition was observed only after melting, but not all molten particles ignited. At 1846~K, the mean melting durations are similar for ignited and non-ignited particles (Figure~\ref{fig:model}d).

In Figure~\ref{fig:experiment}c, the ignited particle brightens rapidly after melting. Its recorded peak total luminosity is about seven times that of the non-ignited particle, and its brightest pixel saturates. For the illustrated non-ignited particle, the inferred temperature rises above the gas temperature to $\sim$2000~K, indicating reaction heating insufficient to trigger ignition under the optical assumptions. It then cools without thermal runaway, but the decline does not show whether or when reaction heating ceased. The abrupt disappearance of the ignited-particle signal is consistent with rapid silicon consumption during gas-phase combustion, whereas the non-ignited particle remains luminous until leaving the observation window. The peak temperature of the non-ignited particle approaches the melting point of crystalline silica. However, the surface oxide is likely amorphous \cite{DealGrove1965} and lacks a well-defined melting point; whether oxide melting is required for ignition therefore remains unclear.

\section{Theoretical analysis}
The model treats each particle as a uniform-temperature silicon core with a concentric $\mathrm{SiO_2}$ shell (Figure~\ref{fig:model}a). A brief description of the model is provided below; full details are given in the Supplementary Material. The contributions of $\mathrm{O_2}$ and $\mathrm{H_2O}$ to the same shell of thickness $X$ are calculated separately using Deal--Grove kinetics \cite{DealGrove1965} and then added:
\begin{equation}
  {\frac{\mathrm{d}X}{\mathrm{d}t}
  =\frac{B_{\mathrm{O_2}}}{A_{\mathrm{O_2}}+2X}
  +\frac{B_{\mathrm{H_2O}}}{A_{\mathrm{H_2O}}+2X}}.
  \label{eq:deal-grove}
\end{equation}
The rate parameters $(A_{\mathrm{O_2}},B_{\mathrm{O_2}})$ and $(A_{\mathrm{H_2O}},B_{\mathrm{H_2O}})$ depend on particle temperature. $B_{\mathrm{O_2}}$ and $B_{\mathrm{H_2O}}$ scale linearly with their respective local partial pressures. Interactions between oxidants are neglected. The kinetic data reported in Ref.~\cite{DealGrove1965} span 973--1473~K; here, the corresponding parameters are extrapolated beyond the silicon melting point (1687~K).

The particle enthalpy balance follows Ref.~\cite{Mi2022}:
\begin{equation}
  \begin{aligned}
    \frac{\mathrm{d}H_{\mathrm{p}}}{\mathrm{d}t}
    &={}\dot Q_{\mathrm{ox}}+hA_{\mathrm{p}}(T_{\mathrm{g}}-T_{\mathrm{p}})
    -\epsilon\sigma A_{\mathrm{p}}(T_{\mathrm{p}}^4-T_{\mathrm{sur}}^4),\\
    \dot Q_{\mathrm{ox}}
    &={}\sum_j q_j^{\mathrm{net}}\rho_{\mathrm{SiO_2}}4\pi r_{\mathrm{Si}}^2
    \frac{\mathrm{d}X_j}{\mathrm{d}t}.
  \end{aligned}
  \label{eq:energy}
\end{equation}
The sum is over $j=\mathrm{O_2},\mathrm{H_2O}$, with $\mathrm{d}X_j/\mathrm{d}t$ given by the corresponding term in Eq.~\eqref{eq:deal-grove}. Here $q_j^{\mathrm{net}}$ is the net heat release per unit oxide mass, while a piecewise $H_{\mathrm{p}}(T_{\mathrm{p}})$ relation includes the latent heat of melting. The convective coefficient follows Ranz--Marshall \cite{RanzMarshall1952}. Measured trajectories and $T_{\mathrm{g}}$ profiles provide the boundary conditions; the initial particle temperature was set to the thermocouple-measured burner-surface temperature ($T_{\mathrm{p},0}=900$~K), and gas composition was calculated from the flow rates assuming complete combustion.

An ideal external oxygen-supply limit was estimated by neglecting oxide-scale and surface-reaction resistance and including the Stefan-flow correction \cite{Spalding1979}:

\begin{equation}
  \dot m_{\mathrm{O_2},\max}
  =\pi d_{\mathrm{p}}\rho_{\mathrm{g}}D_{\mathrm{O_2}}\mathrm{Sh}
  \ln\!\left(\frac{1-Y_{\mathrm{O_2},s}}
  {1-Y_{\mathrm{O_2},\infty}}\right),
  \quad Y_{\mathrm{O_2},s}=0,
  \label{eq:o2-limit}
\end{equation}
where $\mathrm{Sh}=2+0.6\mathrm{Re}^{1/2}\mathrm{Sc}^{1/3}$ \cite{RanzMarshall1952}. Oxygen uptake produces inward Stefan flow, which enhances supply; outward silicon-vapor flow is excluded. Applying the external oxygen-supply limit only during melting gives a lower bound on the melting duration under these assumptions.

\begin{figure}[!htbp]
	\centering
	\includegraphics[trim=45bp 35bp 80bp 23bp,clip,width=0.84\textwidth]{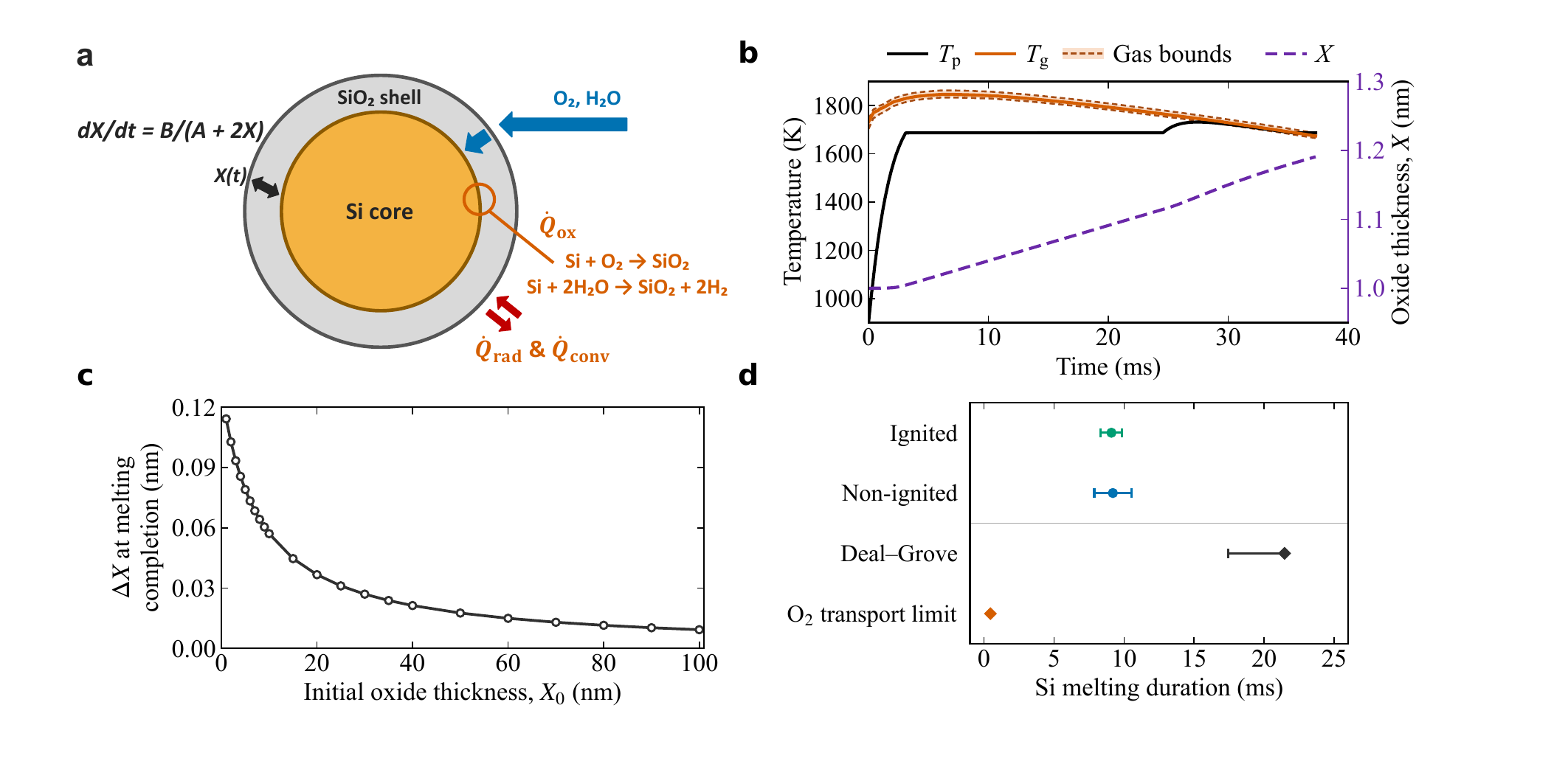}
	\caption{Ignition-model assessment. (a) Core--shell representation, oxidation reactions, and heat transfer. (b) Temperature and oxide-thickness histories for a \SI{30}{\micro\metre} particle at nominal $T_{\mathrm{g}}=1846$~K and $X_0=1$~nm. Shading shows the gas-temperature bounds along the trajectory. (c) Oxide-thickness increase at melting completion versus initial oxide thickness. (d) Melting durations at the same condition. Circles: experimental means with sample standard deviations. Diamonds: reference predictions. Simulation bars span durations from the reference and bounding gas-temperature profiles that yield complete melting.}
	\label{fig:model}
\end{figure}

No thermal runaway occurs for the simulated \SIrange[range-phrase=--,range-units=single]{20}{50}{\micro\metre} particles. The simulated \SI{30}{\micro\metre} particle cools after melting (Figure~\ref{fig:model}b). Near the end of the trajectory, resolidification holds the particle at $T_{\mathrm{m}}$ as the local gas cools below it. Across $X_0=1$--100~nm, the oxide grows by at most 0.12~nm by melting completion (Figure~\ref{fig:model}b,c), too slowly for the heat to affect ignition.

The post-flame Deal--Grove durations (17.42--21.46~ms where melting completes) exceed both experimental means, whereas the external-transport limit is much shorter (Figure~\ref{fig:model}d). This is consistent with additional reaction heating during melting, although other model uncertainties may contribute. Silica softening may enhance oxygen transport. The shell may crack as silicon melts. Liquid silicon may also consume the shell through $\mathrm{Si(l)+SiO_2(s)\rightarrow2SiO(g)}$ \cite{Wachsmuth2012}. Either process can expose liquid silicon to oxygen. The model does not include this reaction or gas-phase oxidation during silicon combustion \cite{Heng2026}. These processes could accelerate oxidation during and after melting.

\section{Conclusions}

At 21\% residual oxygen, smaller silicon particles ignite more readily. All observed ignition events followed melting, but melting alone was not sufficient. The Deal--Grove model predicted no thermal runaway before melting for the particle sizes and heating histories examined.

\FloatBarrier

\section*{Declaration of competing interest}
The authors declare no competing financial interests or personal relationships.

\section*{Acknowledgements}
The authors thank Dr.~H.~Heng (McGill University) for providing the
silicon powder used in this study.

\clearpage
\setcounter{section}{0}
\setcounter{figure}{0}
\setcounter{table}{0}
\setcounter{equation}{0}
\renewcommand{\theHsection}{supp.\arabic{section}}
\renewcommand{\theHfigure}{supp.\arabic{figure}}
\renewcommand{\theHtable}{supp.\arabic{table}}
\renewcommand{\theHequation}{supp.\arabic{equation}}
\renewcommand{\thefigure}{S\arabic{figure}}
\renewcommand{\thetable}{S\arabic{table}}
\renewcommand{\theequation}{S\arabic{equation}}
\pdfbookmark[0]{Supplementary Material}{supplement}
\begin{center}
{\LARGE\bfseries Supplementary Material\par}
\end{center}

\section{Particle imaging}

\begin{figure}[H]
 \centering
 \includegraphics[width=\textwidth]{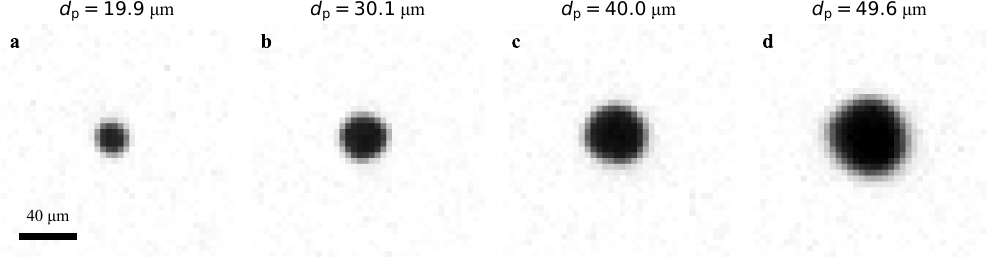}
 \caption{Representative background-subtracted shadow images. The measured equivalent particle diameters are (a) \SI{19.9}{\micro\metre}, (b) \SI{30.1}{\micro\metre}, (c) \SI{40.0}{\micro\metre}, and (d) \SI{49.6}{\micro\metre}. All panels are square and displayed at the same physical scale.}
 \label{fig:shadow-particles}
\end{figure}

The shadow camera recorded particle images at \SI{4}{\micro\metre\per pixel}. Figure~\ref{fig:shadow-particles} shows background-subtracted examples spanning the particle-size range analyzed in the main text.

\begin{figure}[H]
 \centering
 \includegraphics[width=\textwidth]{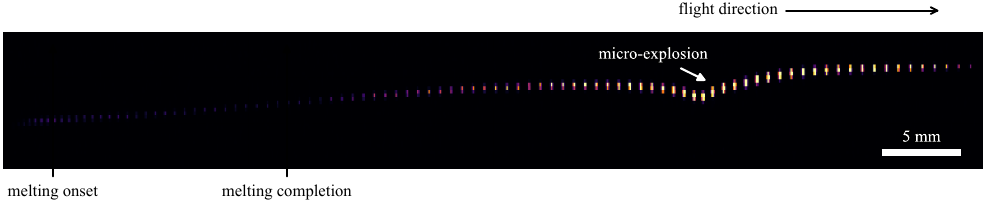}
 \caption{Consecutive raw emission-camera images for a representative ignited particle. The abrupt trajectory deflection is identified as a micro-explosion. The emission-camera scale was \SI{80}{\micro\metre\per pixel}.}
 \label{fig:emission-projection}
\end{figure}

Figure~\ref{fig:emission-projection} shows the emission history of a representative ignited particle as an intensity projection of 94 consecutive raw frames from the camera, which records at 12~bits. The frames were superimposed in the laboratory coordinate system without recentering, producing an image analogous to a long exposure. The recorded trajectory was rotated by 90$^\circ$ only for compact presentation, so the upward particle motion proceeds from left to right. The particle had $d_{\mathrm{p}}=\SI{37.4}{\micro\metre}$. Melting lasted 10.0~ms. The subsequent abrupt trajectory deflection indicates a micro-explosion.

\FloatBarrier

\subsection{Ignition and melting identification}

A tracked particle was classified as ignited if its maximum raw pixel signal reached 4095 digital numbers (DN), the saturation level of the emission camera. With the same camera settings, the high-luminosity events reached saturation, whereas every non-ignited track remained below it. Saturated signals were not used for quantitative pyrometry. Non-ignited particles may still oxidize and self-heat. The emission field spans approximately 0--75.5~mm above its reference plane. The Observation summary worksheet gives mean start and end heights and recording durations by condition, diameter bin, and ignition outcome. It also gives means and sample standard deviations of the heights and times at peak total luminosity, taken at the first recorded frame attaining that peak. This need not be the first saturated frame. In the representative main-text histories, abrupt disappearance of the ignited-particle emission is consistent with rapid silicon consumption, whereas the non-ignited particle remains luminous until leaving the observation window. The optical records do not quantify residual silicon mass.

The melting duration, $\tau_{\mathrm{m}}$, is the interval from the first luminosity peak preceding the melting-related decline to the onset of the sustained slow rise. The latter was located using a derivative threshold above the local baseline plus three robust noise scales and at least 5\% of the maximum slow-rise slope, sustained for three frames. Varying the noise multiplier (2.5--4.0), slope fraction (0.04--0.06), and additional smoothing (0--0.8 frame) had to give onset estimates agreeing within three frames. The frame interval was 0.4~ms. The first-to-final-peak interval is not the melting duration.

For particles classified as non-ignited, the filtered total luminosity at melting completion was assigned 1687~K. The subsequent unsaturated signal was divided by this reference and converted to temperature using the spectral response of the camera, lens, and filter. Changes in diameter (and hence emitting area) and effective liquid-state emissivity were assumed negligible over this post-melting interval. The solid and liquid silicon densities at 1687~K are 2.311 and 2.580~g\,cm$^{-3}$, respectively \cite{si-Ohsaka1997}. At fixed mass, a spherical silicon core therefore contracts by about 3.6\% in diameter (about \SI{1.2}{\micro\metre} for a \SI{33.6}{\micro\metre} core), corresponding to a 7\% decrease in projected area. This is a density-based estimate for the silicon core, not a measurement of the outer oxide diameter. The signal ratio does not span this contraction because its reference is taken after the phase change.

\section{Gas-temperature profiles}

The axial gas-temperature profiles were measured using a type-B thermocouple with a spherical junction approximately 0.50~mm in diameter. The measured junction temperature, $T_{\mathrm{j}}$, was corrected by solving the steady junction balance
\begin{equation}
 h_{\mathrm{j}}A_{\mathrm{j}}(T_{\mathrm{g}}-T_{\mathrm{j}})
 =\epsilon_{\mathrm{j}}\sigma A_{\mathrm{j}}(T_{\mathrm{j}}^4-T_{\mathrm{sur}}^4)
 +\dot Q_{\mathrm{w},1}+\dot Q_{\mathrm{w},2},
 \label{eq:tc-balance}
\end{equation}
where the right-hand side accounts for radiation from the junction and axial heat transfer into the two exposed Pt--Rh wires. The junction emissivity was represented by $\epsilon_{\mathrm{j}}=6.0\times10^{-5}T_{\mathrm{j}}+0.0138$, with temperature in kelvin, following the experimental correlation for a type-B thermocouple junction reported by Hindasageri et al.\ \cite{si-Hindasageri2013}; $T_{\mathrm{sur}}=298.15$~K. The same correlation, evaluated at the local wire temperature, was used for $\epsilon_{\mathrm{w}}$ in Eq.~\eqref{eq:wire}. The convective coefficient was evaluated from
\begin{equation}
 \mathrm{Nu}_{\mathrm{j}}=2+0.6\mathrm{Re}_{\mathrm{j}}^{1/2}\mathrm{Pr}^{1/3},
 \qquad h_{\mathrm{j}}=\frac{\mathrm{Nu}_{\mathrm{j}}k_{\mathrm{g}}}{d_{\mathrm{j}}},
 \label{eq:tc-convection}
\end{equation}
The Ranz--Marshall correlation was used to evaluate $h_{\mathrm{j}}$ \cite{si-RanzMarshall1952}. Temperature-dependent properties of the complete methane-combustion products were evaluated using Cantera 3.0.0 with \texttt{gri30.yaml} \cite{si-Cantera300,si-GRIMech30}.

Axial conduction in each wire, with diameter 0.10~mm and exposed length 5~mm, was obtained from the one-dimensional steady equation
\begin{equation}
 \frac{\mathrm{d}}{\mathrm{d}s}\left(k_{\mathrm{w}}A_{\mathrm{w}}
 \frac{\mathrm{d}T_{\mathrm{w}}}{\mathrm{d}s}\right)
 +h_{\mathrm{w}}P_{\mathrm{w}}(T_{\mathrm{g}}-T_{\mathrm{w}})
 -\epsilon_{\mathrm{w}}\sigma P_{\mathrm{w}}(T_{\mathrm{w}}^4-T_{\mathrm{sur}}^4)=0.
 \label{eq:wire}
\end{equation}
For the wires aligned with the flow, $h_{\mathrm{w}}=2k_{\mathrm{g}}/[d_{\mathrm{w}}\ln(4L_{\mathrm{w}}/d_{\mathrm{w}})]$, where $d_{\mathrm{w}}$ and $L_{\mathrm{w}}$ are the wire diameter and exposed length. Each wire end was set to the local gas temperature. The temperature-dependent relations of Hindasageri et al.\ \cite[Eqs.~(23)--(24)]{si-Hindasageri2013} are $k_{30}=31.383\ln(T_{\mathrm{w}}/\mathrm{K})-134.52$ and $k_{6}=16.065\ln(T_{\mathrm{w}}/\mathrm{K})-54.389$, in W\,m$^{-1}$\,K$^{-1}$. Conductivities were held at their endpoint values outside 300--1800~K. Equations~\eqref{eq:tc-balance}--\eqref{eq:wire} were iterated because the gas properties and heat-transfer coefficients depend on the corrected temperature.

\begin{figure}[H]
 \centering
 \includegraphics[width=0.7\textwidth]{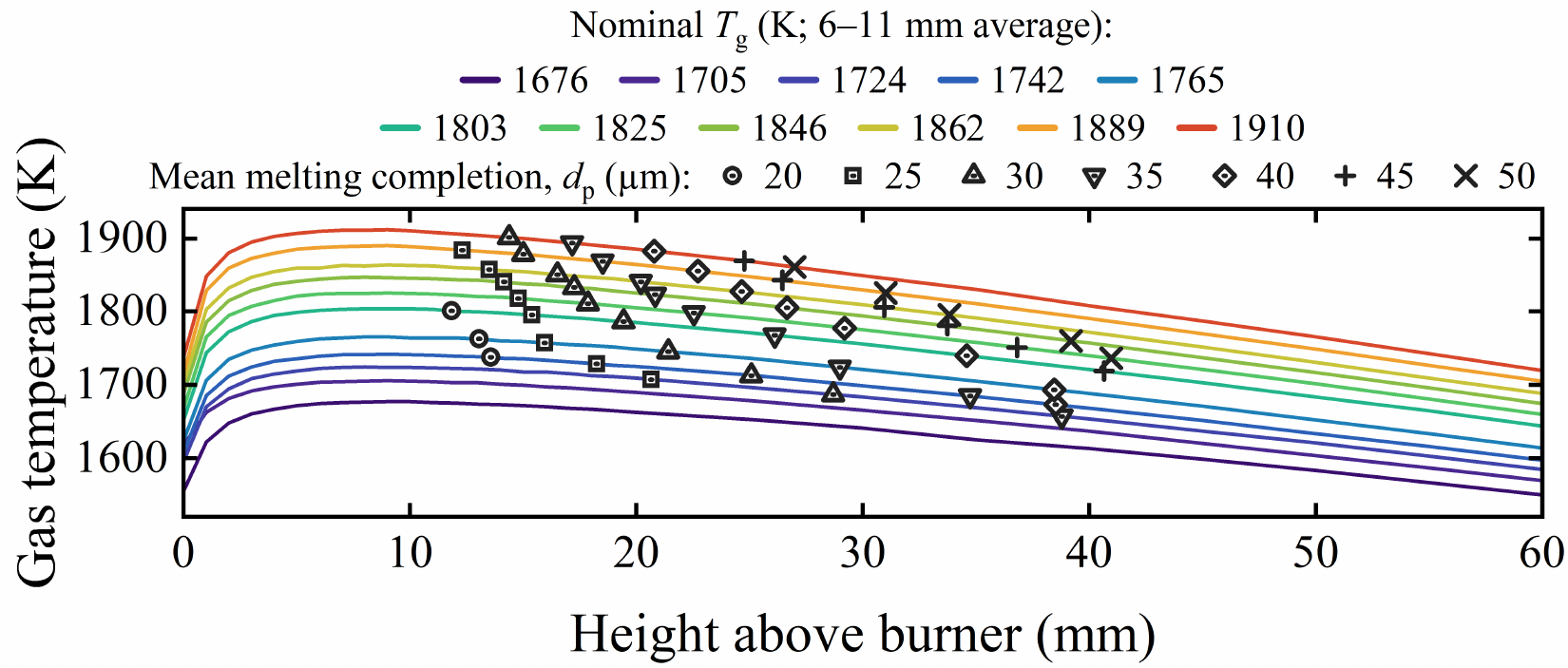}
 \caption{Corrected axial gas-temperature profiles at 21\% residual oxygen. Legend temperatures are the profile averages over 6--11~mm defined by Eq.~\eqref{eq:nominal-temperature}. Symbols indicate the diameter-bin mean height at the end of silicon melting and are plotted at the corresponding local gas temperature ($N\geq10$ per bin).}
 \label{fig:temperature-profiles}
\end{figure}

For each burner condition, the nominal gas temperature was defined from the corrected profile as
\begin{equation}
 T_{\mathrm{g,nom}}=\frac{1}{z_2-z_1}\int_{z_1}^{z_2}T_{\mathrm{g}}(z)\,\mathrm{d}z,
 \qquad z_1=6~\mathrm{mm},\quad z_2=11~\mathrm{mm}.
 \label{eq:nominal-temperature}
\end{equation}
This definition gives $T_{\mathrm{g,nom}}=1676$--1910~K for the 11 conditions considered at 21\% residual oxygen. The corresponding burner flow settings are listed in Table~\ref{tab:gas-flows}. Figure~\ref{fig:temperature-profiles} shows the complete corrected profiles. The symbols mark the diameter-bin mean height at which melting was completed. Their ordinate is the local gas temperature evaluated from the corresponding profile, rather than an independent temperature measurement. Only diameter--temperature bins containing at least ten particles are shown.

\begin{table}[H]
\centering
\caption{Gas-flow settings for the experimental conditions at 21\% residual oxygen. Table~\ref{tab:temperature-sensitivity} gives the reference means and temperature bounds. SLPM denotes standard liters per minute; SCCM denotes standard cubic centimeters per minute. The center-tube N$_2$ flow carried the particles.}
\label{tab:gas-flows}
\scriptsize
\setlength{\tabcolsep}{2.3pt}
\begin{tabular}{@{}llrrrrrrrrrrr@{}}
\toprule
 & & \multicolumn{11}{c}{$T_{\mathrm{g,nom}}$ (K)}\\
Flow stream & Gas & 1676 & 1705 & 1724 & 1742 & 1765 & 1803 & 1825 & 1846 & 1862 & 1889 & 1910\\
\midrule
Outside the tubes, SLPM & O$_2$  & 1.70 & 1.71 & 1.76 & 1.79 & 1.81 & 1.92 & 1.95 & 2.00 & 1.95 & 1.97 & 2.00\\
                         & N$_2$  & 4.80 & 4.65 & 4.63 & 4.51 & 4.50 & 4.60 & 4.52 & 4.50 & 4.50 & 4.38 & 4.32\\
Inside the tubes, SLPM  & O$_2$  & 2.00 & 2.00 & 2.00 & 2.00 & 2.00 & 2.00 & 2.00 & 2.00 & 2.10 & 2.10 & 2.10\\
                         & N$_2$  & 1.20 & 1.20 & 1.20 & 1.20 & 1.20 & 1.20 & 1.20 & 1.20 & 1.20 & 1.20 & 1.20\\
                         & CH$_4$ & 0.750 & 0.770 & 0.790 & 0.805 & 0.820 & 0.850 & 0.868 & 0.883 & 0.906 & 0.925 & 0.941\\
Center tube, SCCM       & N$_2$  & 4 & 4 & 4 & 4 & 4 & 4 & 4 & 4 & 4 & 4 & 4\\
\bottomrule
\end{tabular}
\end{table}

The junction diameter was fixed at 0.50~mm. The bounds account for readout tolerance, junction emissivity and convection, and wire properties. The reference correction assumes conductivities of 35 and 40~W/(m$\cdot$K) for Pt--30\%Rh and Pt--6\%Rh, respectively. The sensitivity calculation uses the temperature-dependent conductivities in Eqs.~(23) and (24) and the alloy emissivities in Table~III of Hindasageri et al.\ (\href{https://doi.org/10.1063/1.4790471}{doi:10.1063/1.4790471}). Table~\ref{tab:temperature-sensitivity} reports bounds on the mean over 6--11~mm.

The manufacturer's tolerance was applied coherently across each profile as $\pm\max(0.0025|\theta_{\mathrm{j}}|,1)$~K, where $\theta_{\mathrm{j}}$ is the junction reading in degrees Celsius. The junction emissivity was varied as $(1\pm0.08)(6.0\times10^{-5}T_{\mathrm{j}}+0.0138)$ using the uncertainty reported for the published emissivity measurements \cite[Tables~III and VII]{si-Hindasageri2013}. Junction convection was varied using Eq.~\eqref{eq:tc-convection} and $\mathrm{Nu}_{\mathrm{j}}=1+(1+\mathrm{Re}_{\mathrm{j}}\mathrm{Pr})^{1/3}\max(1,\mathrm{Re}_{\mathrm{j}})^{0.077}$ \cite{si-Shaddix2017Correction}. The bounds are the minimum and maximum means from Eq.~\eqref{eq:nominal-temperature}, obtained by pairing the lower and upper readings with their corresponding junction emissivities and varying the heat-transfer coefficients and wire properties. They are sensitivity bounds, not confidence limits.

\begin{table}[H]
\centering\small
\caption{Reference nominal gas temperatures and bounds on the mean over 6--11~mm. Nominal labels identify the experimental conditions.}
\label{tab:temperature-sensitivity}

\begin{tabular}{rrrr}
\toprule
Nominal gas temperature (K) & Reference mean (K) & Lower bound (K) & Upper bound (K)\\
\midrule
1676 & 1676.43 & 1665.5 & 1688.6\\
1705 & 1704.71 & 1693.4 & 1717.5\\
1724 & 1723.73 & 1712.2 & 1736.9\\
1742 & 1741.85 & 1730.1 & 1755.4\\
1765 & 1764.54 & 1752.3 & 1778.7\\
1803 & 1803.37 & 1790.8 & 1818.4\\
1825 & 1824.56 & 1811.6 & 1840.2\\
1846 & 1845.89 & 1832.6 & 1862.1\\
1862 & 1862.46 & 1849.0 & 1879.0\\
1889 & 1888.59 & 1874.9 & 1905.9\\
1910 & 1910.33 & 1896.3 & 1928.2\\
\bottomrule
\end{tabular}
\end{table}

The supplementary workbook provides gas-temperature profiles, diameter-bin mean trajectories, and grouped particle statistics. The nominal means use linear interpolation at 6 and 11~mm where required.

\FloatBarrier

\section{Particle model}

\subsection{Geometry, prescribed trajectory, and gas composition}

Each particle was represented by a uniform-temperature silicon core of radius $r_{\mathrm{Si}}$ surrounded by a concentric silica shell of outer radius $r_{\mathrm{p}}$. The instantaneous geometry was reconstructed from the silicon and silica masses:
\begin{equation}
 r_{\mathrm{Si}}=\left(\frac{3m_{\mathrm{Si}}}{4\pi\rho_{\mathrm{Si}}}\right)^{1/3},
 \quad
 r_{\mathrm{p}}=\left(r_{\mathrm{Si}}^3+
 \frac{3m_{\mathrm{SiO_2}}}{4\pi\rho_{\mathrm{SiO_2}}}\right)^{1/3},
 \quad X=r_{\mathrm{p}}-r_{\mathrm{Si}}.
 \label{eq:geometry}
\end{equation}
Thus, $A_{\mathrm{i}}=4\pi r_{\mathrm{Si}}^2$ is the reacting Si/SiO$_2$ interfacial area and $A_{\mathrm{p}}=4\pi r_{\mathrm{p}}^2$ is the external heat-transfer area. Constant condensed-phase densities were used, and curvature corrections to the planar oxidation law were neglected because the oxide was thin relative to the particle radius.

The measured diameter-bin mean trajectory prescribed $z(t)$ and the particle velocity $u_{\mathrm{p}}(t)$. The transient gas boundary condition was obtained by linear interpolation of the relevant corrected profile,
\begin{equation}
 T_{\mathrm{g}}(t)=T_{\mathrm{g}}[z(t)].
 \label{eq:transient-tg}
\end{equation}
Figure~2b shows the two bounding profiles interpolated along the same trajectory; the particle temperature and oxide thickness are from the reference calculation.
The local gas velocity followed from the measured standard volumetric flow rate, burner area, and ideal-gas thermal expansion; 298.15~K was used as the reference temperature of the reported SLPM values. Product composition was calculated from the inlet flow rates by assuming complete methane combustion:
\begin{equation}
 \mathrm{CH_4}+2\mathrm{O_2}\rightarrow \mathrm{CO_2}+2\mathrm{H_2O}.
 \label{eq:methane}
\end{equation}
The remaining oxygen, generated water vapor, carbon dioxide, and supplied nitrogen were normalized to obtain the local oxidant mole fractions and mixture molecular weight.

\subsection{Oxide-layer growth and mass balances}

Silicon oxidation by dry oxygen and water vapor was represented by
\begin{align}
 \mathrm{Si}+\mathrm{O_2}&\rightarrow\mathrm{SiO_2},
 \label{eq:dry-reaction}\\
 \mathrm{Si}+2\mathrm{H_2O}&\rightarrow\mathrm{SiO_2}+2\mathrm{H_2}.
 \label{eq:wet-reaction}
\end{align}
The contributions of the two oxidants, $j=\mathrm{O_2}$ and $\mathrm{H_2O}$, were evaluated independently and added. Both oxidants contribute to the growth of the same SiO$_2$ shell. We use the same total thickness $X$ for both terms in main-text Eq.~(1) and neglect interactions between the oxidants. The differential Deal--Grove relation was used at the instantaneous particle temperature \cite{si-DealGrove1965}:
\begin{equation}
 \frac{\mathrm{d}X}{\mathrm{d}t}
 =\sum_j\frac{\mathrm{d}X_j}{\mathrm{d}t},
 \qquad
 \frac{\mathrm{d}X_j}{\mathrm{d}t}=\frac{B_j}{A_j+2X}.
 \label{eq:dg-rate}
\end{equation}
The temperature and oxidant-pressure dependences were written as
\begin{align}
 B_j(T_{\mathrm{p}},p_j)
 &=\frac{p_j}{p^\circ}B_{0,j}
 \exp\left(-\frac{T_{B,j}}{T_{\mathrm{p}}}\right),
 \label{eq:dg-b}\\
 \left(\frac{B}{A}\right)_j(T_{\mathrm{p}},p_j)
 &=\frac{p_j}{p^\circ}L_{0,j}
 \exp\left(-\frac{T_{L,j}}{T_{\mathrm{p}}}\right),
 \qquad
 A_j=\frac{B_j}{(B/A)_j},
 \label{eq:dg-linear}
\end{align}
where $p^\circ=1$~atm. The Arrhenius representations in Table~\ref{tab:dg} reproduce the dry- and wet-oxidation constants tabulated by Deal and Grove; they are not fitted to the present particle measurements. Those data span 973--1473~K, whereas the present calculation formally extrapolates Eqs.~\eqref{eq:dg-b} and \eqref{eq:dg-linear} through and above the silicon melting point.

\begin{table}[!htbp]
\centering
\caption{Arrhenius coefficients used for the Deal--Grove rate constants.}
\label{tab:dg}
\begin{tabular}{lrrrr}
\toprule
Oxidant $j$ & $B_{0,j}$ (m$^2$ s$^{-1}$) & $T_{B,j}$ (K) & $L_{0,j}$ (m s$^{-1}$) & $T_{L,j}$ (K)\\
\midrule
O$_2$  & $3.6053\times10^{-13}$ & 14923.7 & $2.1426\times10^{-3}$ & 23397.0\\
H$_2$O & $6.2318\times10^{-14}$ & 8186.4  & $1.9148\times10^{-2}$ & 22426.8\\
\bottomrule
\end{tabular}
\end{table}

Oxide formation was evaluated at the Si/SiO$_2$ interface:
\begin{equation}
 \frac{\mathrm{d}m_{\mathrm{SiO_2},j}}{\mathrm{d}t}
 =\rho_{\mathrm{SiO_2}}A_{\mathrm{i}}
 \frac{\mathrm{d}X_j}{\mathrm{d}t},
 \qquad
 \frac{\mathrm{d}m_{\mathrm{Si}}}{\mathrm{d}t}
 =-\frac{M_{\mathrm{Si}}}{M_{\mathrm{SiO_2}}}
 \sum_j\frac{\mathrm{d}m_{\mathrm{SiO_2},j}}{\mathrm{d}t}.
 \label{eq:mass-balance}
\end{equation}
The corresponding positive reactant-consumption and product-formation rates are
\begin{align}
 \dot m_{\mathrm{O_2}}&=\frac{M_{\mathrm{O_2}}}{M_{\mathrm{SiO_2}}}
 \dot m_{\mathrm{SiO_2,O_2}},
 &
 \dot m_{\mathrm{H_2O}}&=\frac{2M_{\mathrm{H_2O}}}{M_{\mathrm{SiO_2}}}
 \dot m_{\mathrm{SiO_2,H_2O}},
 &
 \dot m_{\mathrm{H_2}}&=\frac{2M_{\mathrm{H_2}}}{M_{\mathrm{SiO_2}}}
 \dot m_{\mathrm{SiO_2,H_2O}}.
 \label{eq:species-rates}
\end{align}

\subsection{Particle enthalpy and heat transfer}

The particle state consists of $m_{\mathrm{Si}}$, $m_{\mathrm{SiO_2}}$, and total particle enthalpy $H_{\mathrm{p}}$. The sensible contribution was
\begin{equation}
 H_{\mathrm{sens}}(T)=\frac{m_{\mathrm{Si}}}{M_{\mathrm{Si}}}
 \Delta h_{\mathrm{Si}}(T)
 +\frac{m_{\mathrm{SiO_2}}}{M_{\mathrm{SiO_2}}}
 \Delta h_{\mathrm{SiO_2}}(T),
 \label{eq:sensible-enthalpy}
\end{equation}
where the condensed-phase sensible enthalpies were evaluated from Shomate correlations. Silicon melting was treated by an enthalpy method:
\begin{equation}
 H_{\mathrm{p}}=
 \begin{cases}
 H_{\mathrm{sens}}(T_{\mathrm{p}}), & T_{\mathrm{p}}<T_{\mathrm{m}},\\
 H_{\mathrm{sens}}(T_{\mathrm{m}})+f_{\ell}
 (m_{\mathrm{Si}}/M_{\mathrm{Si}})L_{\mathrm{f}}, & T_{\mathrm{p}}=T_{\mathrm{m}},\\
 H_{\mathrm{sens}}(T_{\mathrm{p}})+(m_{\mathrm{Si}}/M_{\mathrm{Si}})L_{\mathrm{f}},
 & T_{\mathrm{p}}>T_{\mathrm{m}},
 \end{cases}
 \label{eq:enthalpy-melting}
\end{equation}
where $f_{\ell}$ is the molten fraction of the silicon core. Melting starts at $f_{\ell}=0$ and is complete at $f_{\ell}=1$; their time difference defines the simulated melting duration.

Following the isolated-particle formulation of Ref.~\cite{si-Mi2022}, the energy balance was
\begin{equation}
 \frac{\mathrm{d}H_{\mathrm{p}}}{\mathrm{d}t}
 =\dot Q_{\mathrm{ox}}
 +hA_{\mathrm{p}}(T_{\mathrm{g}}-T_{\mathrm{p}})
 -\epsilon\sigma A_{\mathrm{p}}(T_{\mathrm{p}}^4-T_{\mathrm{sur}}^4).
 \label{eq:particle-energy}
\end{equation}
The coefficient $q_j^{\mathrm{net}}$ in Eq.~(2) of the main text collects the reaction, phase-change, and gaseous sensible-enthalpy contributions detailed below:
\begin{align}
 \dot Q_{\mathrm{ox}}={}&q_{\mathrm{O_2}}^{\mathrm{eff}}
 \dot m_{\mathrm{SiO_2,O_2}}
 +q_{\mathrm{H_2O}}^{\mathrm{eff}}
 \dot m_{\mathrm{SiO_2,H_2O}}
 +\dot m_{\mathrm{O_2}}\Delta h_{\mathrm{O_2}}(T_{\mathrm{g}})
 \nonumber\\
 &+\dot m_{\mathrm{H_2O}}\Delta h_{\mathrm{H_2O}}(T_{\mathrm{g}})
 -\dot m_{\mathrm{H_2}}\Delta h_{\mathrm{H_2}}(T_{\mathrm{p}}),
 \label{eq:oxidation-heat}
\end{align}
with
\begin{equation}
 q_{\mathrm{O_2}}=-\frac{\Delta H^\circ_{\mathrm{f,SiO_2}}}{M_{\mathrm{SiO_2}}},
 \qquad
 q_{\mathrm{H_2O}}=-\frac{\Delta H^\circ_{\mathrm{f,SiO_2}}
 -2\Delta H^\circ_{\mathrm{f,H_2O(g)}}}{M_{\mathrm{SiO_2}}},
 \qquad
 q_j^{\mathrm{eff}}=q_j-f_{\ell}\frac{L_{\mathrm{f}}}{M_{\mathrm{SiO_2}}}.
 \label{eq:reaction-heats}
\end{equation}
Thermochemical functions were represented by standard Shomate and NASA-polynomial forms \cite{si-Chase1998,si-McBride2002}.

The convection coefficient was evaluated at $T_{\mathrm{f}}=(2T_{\mathrm{p}}+T_{\mathrm{g}})/3$:
\begin{equation}
 h=\frac{\mathrm{Nu}\,k_{\mathrm{g}}}{d_{\mathrm{p}}},
 \quad
 \mathrm{Nu}=2+0.6\mathrm{Re}^{1/2}\mathrm{Pr}^{1/3},
 \quad
 \mathrm{Re}=\frac{\rho_{\mathrm{g}}|u_{\mathrm{g}}-u_{\mathrm{p}}|d_{\mathrm{p}}}{\mu_{\mathrm{g}}}.
 \label{eq:particle-convection}
\end{equation}
The Ranz--Marshall correlation was applied using the measured particle velocity and the calculated gas velocity \cite{si-RanzMarshall1952}. Radiation was treated as gray exchange with surroundings at 298.15~K. The effective emissivity was interpolated linearly with the silicon liquid fraction,
\begin{equation}
 \epsilon(f_{\ell})=(1-f_{\ell})\epsilon_{\mathrm{s}}
 +f_{\ell}\epsilon_{\ell},
 \qquad \epsilon_{\mathrm{s}}=0.45,
 \quad \epsilon_{\ell}=0.25,
 \label{eq:emissivity-transition}
\end{equation}
consistent with the decrease upon melting reported for silicon \cite{si-MillsCourtney2000}. Thus, the solid value is used before melting, the molten value after melting, and a continuous transition during melting.

Gas-mixture properties were evaluated at $T_{\mathrm{f}}$ and the experimental pressure using Cantera 3.0.0 \cite{si-Cantera300} with the mixture-averaged transport model in \texttt{gri30.yaml} \cite{si-GRIMech30}. The fixed O$_2$/N$_2$/CO$_2$/H$_2$O composition was calculated from Eq.~\eqref{eq:methane}; gas-phase equilibrium was not imposed. Cantera directly supplied $\mu_{\mathrm{g}}$, $k_{\mathrm{g}}$, $c_{p,\mathrm{g}}$, $\rho_{\mathrm{g}}$, and the mixture-averaged O$_2$ diffusivity. Accordingly, $\mathrm{Pr}=c_{p,\mathrm{g}}\mu_{\mathrm{g}}/k_{\mathrm{g}}$ and $\mathrm{Sc}=\mu_{\mathrm{g}}/(\rho_{\mathrm{g}}D_{\mathrm{O_2}})$ were evaluated without an assumed Lewis number.

\subsection{External oxygen-transport limit}

An ideal external oxygen-supply limit was estimated by removing oxide-scale and surface-kinetic resistance during melting, assuming a condensed SiO$_2$ product and no silicon-containing gas outflow. With zero oxygen mass fraction at the particle surface, the maximum inward oxygen flux to a reacting sphere is \cite{si-Spalding1979}
\begin{equation}
 \dot m_{\mathrm{O_2,max}}=\pi d_{\mathrm{p}}\rho_{\mathrm{g}}D_{\mathrm{O_2}}
 \mathrm{Sh}\ln\left(\frac{1-Y_{\mathrm{O_2,s}}}
 {1-Y_{\mathrm{O_2,\infty}}}\right),
 \qquad Y_{\mathrm{O_2,s}}=0,
 \label{eq:external-o2}
\end{equation}
where
\begin{equation}
 \mathrm{Sh}=2+0.6\mathrm{Re}^{1/2}\mathrm{Sc}^{1/3},
 \qquad
 \mathrm{Sc}=\frac{\mu_{\mathrm{g}}}{\rho_{\mathrm{g}}D_{\mathrm{O_2}}}.
 \label{eq:sherwood}
\end{equation}
The corresponding oxide-production rate is
\begin{equation}
 \dot m_{\mathrm{SiO_2}}=
 \frac{M_{\mathrm{SiO_2}}}{M_{\mathrm{O_2}}}
 \dot m_{\mathrm{O_2,max}}.
 \label{eq:external-conversion}
\end{equation}
This limit replaced Deal--Grove resistance only between melting onset and completion. The resulting duration is a lower bound under these assumptions. For inward oxygen uptake, the Stefan correction increases supply relative to pure diffusion by $-\ln(1-Y_{\mathrm{O_2,\infty}})/Y_{\mathrm{O_2,\infty}}$, approximately 1.14 at the representative condition (far-field oxygen mass fraction 0.237, or 21.1\% oxygen by mole). The silica shell is deliberately not retained as a transport barrier in this limit.

\subsection{Parameters and numerical solution}

Table~\ref{tab:parameters} lists the principal fixed parameters. All reported calculations used the nominal diameter of each bin and $T_{\mathrm{p},0}=900$~K, corresponding to the thermocouple-measured burner-surface temperature. The baseline initial oxide thickness was $X_0=1$~nm; the initial-thickness sensitivity calculation varied $X_0$ from 1 to 100~nm without otherwise changing the model.

\begin{table}[t]
\centering
\caption{Principal particle-model parameters.}
\label{tab:parameters}
\begin{tabularx}{\textwidth}{@{}l l l Y@{}}
\toprule
Quantity & Symbol & Value & Source or use\\
\midrule
Silicon melting point & $T_{\mathrm{m}}$ & 1687 K & \cite{si-MillsCourtney2000}\\
Silicon latent heat & $L_{\mathrm{f}}$ & 50.21 kJ mol$^{-1}$ & \cite{si-MillsCourtney2000}\\
Silicon density & $\rho_{\mathrm{Si}}$ & 2329 kg m$^{-3}$ & Constant model value\\
Silica density & $\rho_{\mathrm{SiO_2}}$ & 2200 kg m$^{-3}$ & Constant model value\\
Silica formation enthalpy & $\Delta H^\circ_{\mathrm{f,SiO_2}}$ & $-910.856$ kJ mol$^{-1}$ & \cite{si-Chase1998}\\
Water-vapor formation enthalpy & $\Delta H^\circ_{\mathrm{f,H_2O(g)}}$ & $-241.826$ kJ mol$^{-1}$ & \cite{si-Chase1998}\\
Effective emissivity & $\epsilon$ & 0.45 solid; 0.25 molten & Linear in $f_{\ell}$ during melting\\
Radiative surroundings & $T_{\mathrm{sur}}$ & 298.15 K & Model boundary condition\\
Pressure & $p$ & 101325 Pa & Experimental condition\\
Standard-flow temperature & $T_{\mathrm{std}}$ & 298.15 K & Alicat reference condition\\
Gas transport model & -- & Mixture-averaged & Cantera 3.0.0/GRI-Mech 3.0 \cite{si-Cantera300,si-GRIMech30}\\
Initial particle temperature & $T_{\mathrm{p},0}$ & 900 K & Burner-surface measurement\\
Baseline initial oxide thickness & $X_0$ & 1 nm & Baseline calculation\\
\bottomrule
\end{tabularx}
\end{table}

The stiff equations for $m_{\mathrm{Si}}$, $m_{\mathrm{SiO_2}}$, and $H_{\mathrm{p}}$ were integrated using MATLAB's \texttt{ode15s} variable-order backward-differentiation solver. Relative tolerance was $10^{-7}$; absolute tolerances were $10^{-16}$~kg for each condensed-phase mass and $10^{-11}$~J for enthalpy. The maximum step was $10^{-4}$~s for the Deal--Grove calculations and $5\times10^{-6}$~s for the external-transport limit. Integration continued along the measured trajectory to the upper boundary of the temperature profile. Melting onset and completion times were located by linear interpolation of the enthalpy crossings corresponding to $f_{\ell}=0$ and 1, respectively.

For comparison with the \SI{30}{\micro\metre} simulation in Figure~2d, experimental melting durations more than three scaled median absolute deviations from the median were excluded. The scale is $1.4826\,\mathrm{median}|\tau_{\mathrm{m}}-\mathrm{median}(\tau_{\mathrm{m}})|$. The reference external oxygen-transport limit gives 0.456~ms. The accompanying MATLAB example reproduces the reference Deal--Grove calculation.

At 1846~K, in the diameter range \SIrange[range-phrase=--,range-units=single]{27.5}{32.5}{\micro\metre}, the mean melting durations are $9.09\pm0.77$~ms for ignited particles ($N=316$) and $9.20\pm1.32$~ms for non-ignited particles ($N=49$), with sample standard deviations. The same filter is applied separately to each subgroup. With Deal--Grove kinetics, melting is incomplete at the lower temperature bound and takes 17.42~ms at the upper bound and 21.46~ms at the reference profile. The external oxygen-transport limit gives durations of 0.453--0.459~ms.

\FloatBarrier

\end{document}